\documentclass[sigconf,nonacm]{acmart}

\usepackage{algorithm}
\usepackage{algorithmic}
\usepackage{booktabs}
\usepackage[detect-all]{siunitx}
\usepackage{enumitem}
\usepackage{balance}

\newcommand{\Lbs}{L}                          %
\newcommand{\lvl}{m}                          %
\newcommand{\ind}[1]{\left[#1\right]}         %
\newcommand{\gcode}{g}                        %
\DeclareMathOperator*{\argmax}{arg\,max}

\begin{document}

\title{Gate-Coded Stochastic Computing: FPGA Neural-Network Accelerators with Runtime-Programmable Logic-Gate Synapses}

\author{Sheng Lu}
\orcid{0009-0001-2570-0690}
\affiliation{%
  \department{Department of Electrical Engineering}
  \institution{The University of Texas at Arlington}
  \city{Arlington}
  \state{Texas}
  \country{USA}}
\email{sxl2408@mavs.uta.edu}

\author{Chenyun Pan}
\orcid{0000-0001-9161-1728}
\affiliation{%
  \department{Department of Electrical Engineering}
  \institution{The University of Texas at Arlington}
  \city{Arlington}
  \state{Texas}
  \country{USA}}
\email{chenyun.pan@uta.edu}

\renewcommand{\shortauthors}{Sheng Lu and Chenyun Pan}

\begin{abstract}
Stochastic computing (SC) replaces multipliers with logic gates, but SC neural-network accelerators still store every numeric weight
and convert it into a bitstream with its own stochastic number generator. We observe that on an FPGA the natural SC operator is the
lookup table (LUT) itself, and propose a gate-coded SC accelerator architecture built around it. Each synapse is a two-input Boolean
function whose truth table is written at run time into distributed LUTRAM and addressed directly by the activation bitstream and a
shared reference bitstream, so the FPGA's LUTs evaluate the synapses without multipliers, DSP slices or weight-side stream
generators, and one configuration bitstream runs any model of matching structure. Deterministic full-period bitstreams give the
synapse output a closed form, which enables bit-exact verification and a gradient-free conversion of trained networks into gate
codes. On a Zynq XC7Z020, a directly trained gate-coded LeNet-5 reaches 98.96\,\% on MNIST at \num{217375}~images/s and a
converted VGG16 91.35\,\% on CIFAR-10 at 185.5~images/s. After implementation, an optimized gate engine needs 8\,\% fewer LUTs than
INT4 at stream length 16; cycle and area models show fewer LUTs than both INT3 and INT4 at stream lengths 8 and 4, at some loss
of accuracy.
\end{abstract}


\maketitle

\section{Introduction}
\label{sec:intro}

Conventional stochastic neural-network accelerators replace multipliers with logic gates, but each numerical weight still has to
be stored and converted into a stochastic representation. This paper asks whether the numerical multiplicative weight operand, the
numeric weight that multiplies the activation, can be removed altogether. The question is especially important on an FPGA, where
arithmetic resources, weight precision and off-chip bandwidth together bound an accelerator~\cite{sze2017efficient,umuroglu2017finn};
the XC7Z020 has 220 DSP slices, but low-bit multipliers can also use LUTs, so we target efficient use of soft logic.

Stochastic computing (SC) encodes a value by the density of ones in a bitstream, so a single AND or XNOR gate multiplies two values
and a counter adds them~\cite{gaines1969stochastic,alaghi2013survey}; SC neural-network accelerators use this to replace the
multipliers of a CNN with logic gates~\cite{ren2017scdcnn,li2019heif,frasser2023fully,lu2026energy}. The savings are paid for at the boundary of the
stochastic domain: every operand must first be converted into a bitstream by a stochastic number generator (SNG), a random source
followed by a comparator, and the SNGs take up the majority of the circuit
area~\cite{salehi2020lowcost,jenson2016deterministic}, in some cases as much as 90\,\%~\cite{salehi2020lowcost}. With mutually
independent pseudo-random streams the product also carries a random error that falls only as the stream length grows, and the
accumulative parallel counter (APC) that returns the result to the binary domain grows with the fan-in.

Prior work shares one random source among many SNGs~\cite{salehi2020lowcost}, replaces the comparator by a multiplexer chain or a
weighted binary generator~\cite{baker2022multiplexer}, makes SC exact with deterministic complete-period
bitstreams~\cite{jenson2016deterministic,najafi2018deterministic}, and approximates the
APC~\cite{romaszkan2020acoustic}. Complete SC CNNs have been built on this basis, including a fully parallel LeNet-5 that exploits
correlation to reduce the number of SNGs~\cite{frasser2023fully}, an SC LeNet-5 on an XC7Z020~\cite{muthappa2020hardware}, and a
small CNN that uses neither DSP slices nor block RAM~\cite{lee2024stochastic}. These designs keep a numeric weight operand, as a stream or
as the binary operand of a stochastic multiplier~\cite{sim2017new}, with an SNG count that depends on sharing and scheduling; we
store a 4-bit gate code instead, removing the per-synapse multiplicative weight operand.

\begin{figure*}[!t]
  \centering
  \includegraphics[width=0.95\textwidth]{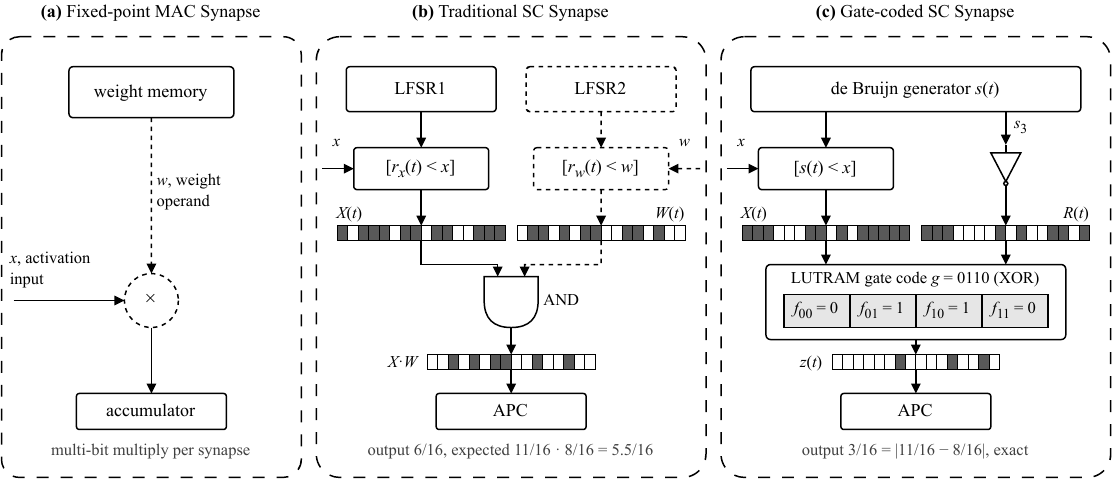}
  \Description{Three side-by-side block diagrams of one synapse: a fixed-point multiply-accumulate reading a weight from memory; a traditional stochastic-computing synapse with two random number generators feeding an AND gate; and the gate-coded synapse, a 4-bit truth table in LUTRAM read by the activation stream and a shared reference stream, with 16-clock example bit strips.}
  \caption{Three ways to realize a synapse. (a)~A fixed-point MAC reads a weight operand from memory. (b)~A traditional SC synapse
  turns $x$ and $w$ into streams with two random sources and multiplies them with an AND gate, approximately: 11/16 and 8/16 give
  6/16 instead of 5.5/16. (c)~The gate-coded synapse stores a 4-bit truth table $\gcode$ in LUTRAM and reads it with the
  activation stream and the shared $R(t)=\neg s_3(t)$, without sampling error: $\gcode=0110$ gives $|11/16-8/16|=3/16$
  (Proposition~\ref{prop:count}). Strips: 16 clocks, dark~$=1$; dashed: the numerical weight paths (multiplicative operand and its
  SNG) that (c) does not have.}
  \label{fig:concept}
\end{figure*}

This paper removes the multiplicative operand instead: a synapse is one of the 16 two-input Boolean functions of the
activation stream and a reference stream shared by the layer. On an FPGA such a function is exactly a lookup table: we store its
4-bit truth table in distributed LUTRAM and address it with the current bits of the two streams, so the LUT's own read
multiplexer selects the gate, and since the tables are written at run time, one configuration bitstream runs any model that
matches the engine. This removes the multiplication and the conventional SNGs. As SC networks are also hard to train and to
convert accurately from floating-point models, we use a deterministic stream generator and an efficient conversion. The contributions are:

\begin{itemize}[leftmargin=*,topsep=2pt,itemsep=0pt,parsep=0pt]
\item The gate-coded synapse: the weight becomes the truth table of a two-input gate, programmable at run time, stored in
distributed LUTRAM and evaluated without multipliers or weight-side SNGs.
\item A closed form for the count over complete-period deterministic streams, which is the golden model for bit-exact
verification and enables a gradient-free conversion of trained FP32 networks using unlabeled images.
\item Two accelerators on a Zynq XC7Z020, LeNet-5 with all codes on chip and VGG16 streaming its codes from DDR, both bit-exact on
the board on all \num{10000} test images.
\item Compared with mainstream 3-bit and 4-bit quantization, the design trades accuracy for throughput through the stream length
and, at short streams (low precision), uses area more efficiently.
\end{itemize}

\section{Background and Related Work}
\label{sec:related}

\subsection{Stochastic Computing Basics}
\label{sec:rw_sc}

Stochastic computing encodes a value as the density of ones in a bitstream, so that single gates act as arithmetic
operators~\cite{gaines1969stochastic}; surveys cover its formats and limits~\cite{alaghi2013survey}. \figurename~\ref{fig:concept} contrasts three ways of realizing one synapse. A fixed- or floating-point
accelerator (a) brings a multi-bit weight from memory to a multiplier, which on an FPGA occupies a DSP slice or, at low bit width, LUT logic.

An SC accelerator (b) removes the multiplier: SNGs turn each operand into a stream, an AND gate multiplies them in the unipolar
format (XNOR in the bipolar one), and an APC accumulates the products, so it still implements a multiply-accumulate (MAC). The
arithmetic is approximate ($6/16$ instead of $5.5/16$ in \figurename~\ref{fig:concept}(b)), and the error falls only with the
stream length. What a gate computes also depends on the correlation of the two streams: an AND gate approximates the product only when the streams are
independent. Alaghi and Hayes tabulated the functions of the two-input gates at the extreme
correlations~\cite{alaghi2013exploiting}: when the two streams are maximally positively correlated, for example because they come
from one random source, an AND gate gives the minimum of the two values, an OR gate the maximum, and an XOR gate the absolute
value of their difference.

At the network level, prior work has built SC inner-product, pooling and activation blocks~\cite{ren2017scdcnn,li2019heif} and
has implemented small networks such as LeNet-5 on FPGAs~\cite{frasser2023fully,muthappa2020hardware,lee2024stochastic} and on
emerging devices such as reconfigurable field-effect transistors~\cite{lu2026energy}. In all of them a synapse still carries a
numeric weight and the neuron still performs a multiply-accumulate, and among the works we surveyed none shows an SC accelerator on a
board with a VGG-class network on CIFAR-10.

The gate-coded synapse (\figurename~\ref{fig:concept}(c)) exploits exactly this maximal correlation and no longer computes
``weight times activation''. Its inputs are the activation stream $X(t)=\ind{s(t)<\lvl}$ and the layer's reference stream
$R(t)=\ind{s(t)<8}$, both threshold functions of one de Bruijn state $s(t)$, and its parameter is a 4-bit truth table $\gcode$ in
distributed LUTRAM, read at $(X(t),R(t))$ in every clock. The code therefore selects not a factor but a response function: for
$\lvl=11$, $X$ gives $11/16$, AND $\min(11/16,8/16)=8/16$, OR $\max=11/16$ and XOR $|11/16-8/16|=3/16$; Table~\ref{tab:gates} lists the responses of all 16 codes, including the constants and
complements. A gate-coded neuron
computes $C_j=\sum_i c_{\gcode_{ji}}(\lvl_i)$, a sum of the piecewise-linear responses selected by its codes, rather than
$\sum_i w_{ji}x_i$; the magnitude of a weight is carried by one scale per output channel, folded with the bias, batch
normalization and activation into 16 thresholds (Sections~\ref{sec:neuron} and~\ref{sec:models}).

\subsection{Logic Neural Networks}
\label{sec:rw_logic}

A second route that uses no numerical weights is the logic neural network: each node is a Boolean function of small fan-in whose
truth table is learned, so a trained network fits into FPGA lookup tables (LUTs) and can be synthesized directly into a netlist
that needs neither multipliers nor weight memory. There are three main classes.

The first is the weightless neural network, going back to WISARD~\cite{aleksander1984wisard}, in which groups of input bits
address RAM lookup tables whose hits are counted per class. Recent weightless networks have been mapped to FPGAs including an
XC7Z020~\cite{bacellar2024differentiable}, where a
hybrid with quantized front layers reaches 84.62--88.23\,\% on CIFAR-10 in out-of-context synthesis~\cite{jadhao2025hybrid}.

The second is the LUT network: LUTNet replaces the XNOR of a binary network with learned multi-input LUTs~\cite{wang2019lutnet}; LogicNets and
the PolyLUT family first train quantized neurons of bounded fan-in and then enumerate each neuron into a truth
table~\cite{umuroglu2020logicnets,andronic2023polylut}. NullaNet samples the neurons of a trained
binary-activation network into truth tables on the training inputs and obtains, by Boolean logic minimization, logic that needs
no parameter memory~\cite{nazemi2019energy}.

\begin{figure}[!t]
  \centering
  \includegraphics[width=\columnwidth]{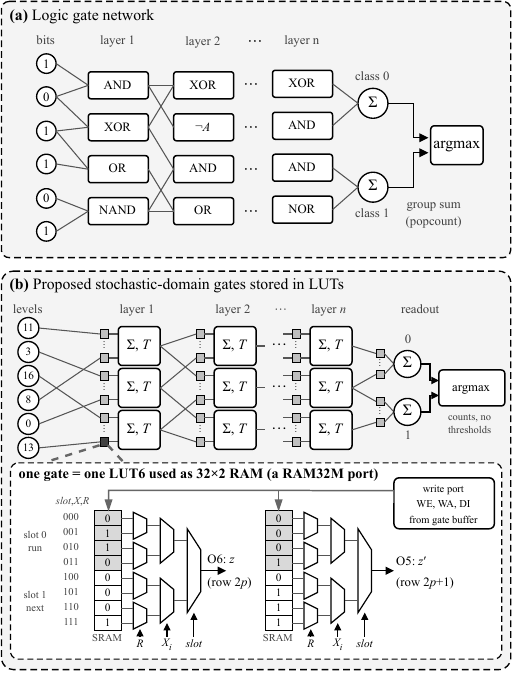}
  \Description{Comparison of a logic gate network, with one learned two-input gate per node over fixed random wiring, and the proposed neuron, with one gate per connection between each activation stream and the shared reference stream, a counter over 16 clocks and 16 thresholds; the truth tables are read from a LUT used as 32-by-2 RAM with two slots.}
  \caption{(a)~A logic gate network learns one of the 16 two-input functions per node over fixed random wiring and is compiled
  into a netlist. (b)~Ours puts a gate on every \emph{connection}, between the activation stream $X_i$ and the shared $R$, and a
  neuron counts its fan-in over 16 clocks and applies 16 thresholds. Each truth table is read from a lookup table used as
  $32\times2$ RAM at $\{\mathit{slot},X_i,R\}$; O6 and O5 serve the two rows of a pair and the write port fills the idle slot.}
  \label{fig:logicnet}
\end{figure}

The third is the differentiable logic gate network (\figurename~\ref{fig:logicnet}(a)), which makes the gate itself
trainable: each node holds a probability distribution over the 16 two-input Boolean functions, training relaxes the discrete
choice of gate into a trainable form by a softmax~\cite{petersen2022deep}, and at
deployment each node takes the gate of highest probability; the nodes are joined by fixed random wiring, and the class score is
a group sum of the output bits. The convolutional variant reaches 86.29\,\% on CIFAR-10 in software and 80.17\,\% on a Virtex
UltraScale+ VU13P~\cite{petersen2024convolutional}.

These designs need no multipliers and mostly no DSP slices, but they compile the model into the circuit, so a new model needs a
new synthesis, and hard-wiring limits their scale: in~\cite{bacellar2024differentiable} a logic gate network and two-input weightless
networks could not be routed at CIFAR-10 size. These methods differ in activation precision and parameter
representation: LogicNets and PolyLUT enumerate quantized neurons into truth tables, and the tiled LUTNet~\cite{wang2020lutnet},
the most relevant comparison, streams parameters into LUT inputs to select functions at run time. Ours combines multilevel unary
activations, per-connection gate codes and a reusable LUTRAM engine that loads any model it supports at run time.

\figurename~\ref{fig:logicnet}(b) shows our approach, which also learns two-input Boolean functions but differs in four
respects. (i)~The gate moves from the node to the connection: we keep a conventional convolutional or fully connected structure and
replace only the weight on each connection by a gate on its activation stream $X_i$ and the layer's reference stream $R$, so a
trained network maps to gate codes weight by weight (Section~\ref{sec:models}). (ii)~Activations take 17 levels, carried by
16-clock bitstreams, and a neuron counts the ones of its gates and compares the count with 16 thresholds. (iii)~The truth table is
data, not circuit: each 4-bit table is written into distributed LUTRAM, a 6-input LUT used as $32\times2$ RAM addressed by $X_i$ and
$R$, so the same physical gate array is reused across layers and tiles, while model storage and transfer still grow with the
network; the
\num{14.7}~million convolution synapses of VGG16 (about 7.4\,MB of codes) stay in DDR and run on \num{8192} gate lanes.
(iv)~Code loading overlaps computation: one LUT holds the tables of two neighboring rows, which see the same $X_i$ and $R$, and a
slot address bit separates the table in use from the one being written for the next tile (Section~\ref{sec:lutram}).

Numerically, a hidden gate layer is exactly a ternary
layer~\cite{courbariaux2015binaryconnect,rastegari2016xnor,li2016ternary} on a two-segment split of its input
(Proposition~\ref{prop:count}), with the ``ternary weights'' stored as gate codes and executed by a LUT read. Learned edge
nonlinearities also appear in Kolmogorov--Arnold networks~\cite{liu2025kan} and FPGA networks with learnable
activations~\cite{singh2025compressing,jiang2024efficient}; ours is one of nine fixed two-piece shapes selected by the gate code.

\section{The Gate-Coded Synapse}
\label{sec:synapse}

This section defines the arithmetic that both accelerators implement. The correlation algebra of two-input gates on correlated streams is due to Alaghi and
Hayes~\cite{alaghi2013exploiting}; what we add is a synapse that carries no numerical multiplicative weight operand and a choice
of stream generation under which its count has a simple closed form.

\subsection{Bitstreams and Their Closed-Form Count}
\label{sec:streams}

\begin{figure}[!t]
  \centering
  \includegraphics[width=\columnwidth]{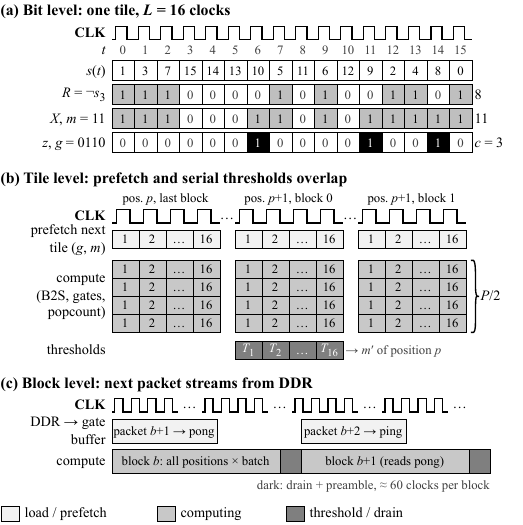}
  \Description{Timing diagrams at three levels: the 16 clocks of the state, reference and activation streams and an XOR synapse output for level 11; the tile schedule with prefetching of the next tile's codes and levels; and the block schedule with packets streamed from DDR during computation.}
  \caption{Timing at three levels. (a)~One period ($\Lbs=16$) of $s(t)$, $R(t)$ and $X(t)$ for $\lvl=11$, and $z(t)$ of an XOR
  synapse, with $c=3$ by Proposition~\ref{prop:count}. (b)~Tile level: the next tile's codes and levels are prefetched while the
  $P/2$ row pairs run, and a finished position's 16 threshold clocks overlap the next tile. (c)~Block level (VGG16): the next
  packet streams from DDR while the current block runs, with about 60 clocks of drain and preamble between blocks.}
  \label{fig:timing}
\end{figure}

All streams of a layer are derived from a single 4-bit state $s(t)$, $t=0,\dots,\Lbs-1$, $\Lbs=16$, produced by a de Bruijn
generator~\cite{debruijn1946combinatorial}: a 4-bit Fibonacci LFSR ($x^4+x+1$) extended by a NOR term that inserts the all-zero
state, so that $s(t)$ visits each of the 16 values exactly once per period ($1,3,7,15,14,13,10,5,11,6,12,9,2,4,8,0$ from state
1). Such zero-augmented LFSRs have been used in front of
comparator-based generators before~\cite{baker2022multiplexer}; the generator costs four flip-flops. Only the set of visited
states matters, so a binary counter would give identical counts.

An activation is an integer level $\lvl\in\{0,\dots,16\}$, which a 4-bit comparator (binary-to-stochastic converter, B2S) turns
into the stream
\begin{equation}
  X(t)=\ind{s(t)<\lvl},
  \label{eq:b2s}
\end{equation}
carrying exactly $\lvl$ ones per period, while the second input of every synapse is the reference stream
\begin{equation}
  R(t)=\neg s_3(t)=\ind{s(t)<8},
  \label{eq:ref}
\end{equation}
broadcast to the whole layer. A tile of computation spans one period, so the generator never resets. Every stream is a threshold
function of the same state, so any two are maximally positively correlated in the sense of~\cite{alaghi2013exploiting}, and with
a full period nothing in the computation is random: the arithmetic is deterministic unary
computing~\cite{jenson2016deterministic}. We keep the SC terminology because the accelerators execute these gates on
the bitstreams clock by clock (\figurename~\ref{fig:timing}(a)).

\label{sec:exact}
\begin{proposition}
\label{prop:count}
Let $s(t)$ take each value in $\{0,\dots,15\}$ exactly once for $t=0,\dots,15$, let $\gcode$ be the truth table
$(f_{00},f_{01},f_{10},f_{11})$ of the synapse, and let $z(t)=f_{X(t)R(t)}$. Then for every code $\gcode$ and level $\lvl$ the
count of the synapse over one period is
\begin{equation}
  c(\lvl)\triangleq\sum_{t=0}^{15}z(t)=\kappa+\alpha\,a+\beta\,b,
  \label{eq:count}
\end{equation}
with $a=\min(\lvl,8)$, $b=\max(\lvl-8,0)$, $\kappa=8(f_{01}+f_{00})$, $\alpha=f_{11}-f_{01}$ and $\beta=f_{10}-f_{00}$.
\end{proposition}

\begin{proof}
By \eqref{eq:b2s} and \eqref{eq:ref}, $(X,R)=(1,1)$ exactly when $s<\min(\lvl,8)$, which happens on $a$ clocks; $(1,0)$ when
$8\le s<\lvl$, on $b$ clocks; $(0,1)$ when $\lvl\le s<8$, on $8-a$ clocks; and $(0,0)$ when $s\ge\max(\lvl,8)$, on $8-b$ clocks.
Hence $c=f_{11}a+f_{10}b+f_{01}(8-a)+f_{00}(8-b)$, which rearranges to~\eqref{eq:count}.
\end{proof}

Three consequences shape the rest of the paper.

First, the count is independent of the state order but needs a complete period: a plain maximal-length 4-bit LFSR never visits the
all-zero state, which breaks~\eqref{eq:count} and, with the same trained gates, lowers our gate LeNet-5 from 98.96\,\% to
97.46\,\%.

Second, the count has a closed form: with a full period it equals the intended two-piece arithmetic whatever the order of the
states, as known for full-period deterministic streams~\cite{jenson2016deterministic,najafi2018deterministic}. The integer
$C=\sum_{i=1}^{N}c_i$ of every neuron with fan-in $N$ is computed offline without simulating clocks (for conversion and golden values; inference on the hardware still runs all
$\Lbs$ clocks), and the clock-by-clock hardware, a
bit-level simulation and the closed form agree bit for bit, which gives golden values for every layer boundary at the speed of
integer inference (Section~\ref{sec:bitexact}).

\label{sec:ternary}Third, a gate layer has a ternary structure. Since $\alpha,\beta\in\{-1,0,1\}$, a layer of gate synapses is exactly a layer with
ternary weights acting on the two-segment split $(a,b)$ of its input levels, plus the bias $\sum_i\kappa_i$. In centered
coordinates $x=\lvl-8\in\{-8,\dots,8\}$,
\begin{equation}
  c=\kappa+8\alpha+\alpha\min(x,0)+\beta\max(x,0),
  \label{eq:twopiece}
\end{equation}
so each synapse is a two-piece linear function of its input with slopes in $\{-1,0,1\}$ on either side of the midpoint. The gate
network is thus not a new function class (it contains a ternary layer on $\lvl$ as the case $\alpha=\beta$); our claim concerns its
gate-coded realization, onto which trained weights are mapped (Section~\ref{sec:models}).

\subsection{A Truth Table in LUTRAM Defines the Gate}
\label{sec:gate}

A synapse stores a 4-bit code $\gcode=8f_{00}+4f_{01}+2f_{10}+f_{11}$, the truth table of an arbitrary two-input Boolean
function, and outputs
\begin{equation}
  z(t)=f_{X(t)R(t)}=\gcode\bigl[3-\bigl(2X(t)+R(t)\bigr)\bigr],
  \label{eq:gate}
\end{equation}
where $\gcode[i]$ is bit $i$ of $\gcode$. Functionally this is a 4:1 multiplexer whose data inputs are the code bits and whose
select lines are $X$ and $R$; in our accelerators it is simply a read. The four bits are held in a 6-input LUT configured as
$32\times2$ distributed RAM (LUTRAM), written through its write port at run time, with $\{X,R\}$ in its read address, so the
multiplexer is the one already inside the LUT (\figurename~\ref{fig:logicnet}(b), Section~\ref{sec:lutram}). The code needs no
decoding: AND is $0001$, XOR is $0110$, NOR is $1000$.

Table~\ref{tab:gates} lists all 16 codes with the constants of~\eqref{eq:count}. All nine pairs $(\alpha,\beta)$ occur; codes
that share a pair differ only in $\kappa$ (codes 1 and 11, 2 and 7, 4 and 14, 8 and 13, and 0, 5, 10 and 15), and codes 5 ($R$)
and 10 ($\neg R$) coincide, so the 16 codes realize 15 distinct count functions. In a hidden layer the thresholds absorb the
bias (Section~\ref{sec:neuron}), so only the nine pairs matter; only in the readout, which has no thresholds, does $\kappa$ act
as a per-class bias.

\begin{table}[t]
\centering
\caption{The 16 gate synapses $z=\gcode[3-(2X+R)]$ and their exact counts over one $\Lbs=16$ period,
$c(\lvl)=\kappa+\alpha a+\beta b$ with $a=\min(\lvl,8)$ and $b=\max(\lvl-8,0)$.}
\label{tab:gates}
\setlength{\tabcolsep}{4.2pt}
\renewcommand{\arraystretch}{1.05}
\begin{tabular*}{\columnwidth}{@{\extracolsep{\fill}}r c l l r r r@{}}
\toprule
$\gcode$ & $f_{00}f_{01}f_{10}f_{11}$ & $z(X,R)$ & $c(\lvl)$ & $\kappa$ & $\alpha$ & $\beta$ \\
\midrule
0  & 0000 & $0$ (FALSE)            & $0$         & 0  & 0  & 0  \\
1  & 0001 & $X\wedge R$ (AND)      & $a$         & 0  & 1  & 0  \\
2  & 0010 & $X\wedge\neg R$        & $b$         & 0  & 0  & 1  \\
3  & 0011 & $X$                    & $\lvl$      & 0  & 1  & 1  \\
4  & 0100 & $\neg X\wedge R$       & $8-a$       & 8  & $-1$ & 0  \\
5  & 0101 & $R$                    & $8$         & 8  & 0  & 0  \\
6  & 0110 & $X\oplus R$ (XOR)      & $8-a+b$     & 8  & $-1$ & 1  \\
7  & 0111 & $X\vee R$ (OR)         & $8+b$       & 8  & 0  & 1  \\
8  & 1000 & $\neg(X\vee R)$ (NOR)  & $8-b$       & 8  & 0  & $-1$ \\
9  & 1001 & $\neg(X\oplus R)$ (XNOR) & $8+a-b$   & 8  & 1  & $-1$ \\
10 & 1010 & $\neg R$               & $8$         & 8  & 0  & 0  \\
11 & 1011 & $X\vee\neg R$          & $8+a$       & 8  & 1  & 0  \\
12 & 1100 & $\neg X$               & $16-\lvl$   & 16 & $-1$ & $-1$ \\
13 & 1101 & $\neg X\vee R$         & $16-b$      & 16 & 0  & $-1$ \\
14 & 1110 & $\neg(X\wedge R)$ (NAND) & $16-a$    & 16 & $-1$ & 0  \\
15 & 1111 & $1$ (TRUE)             & $16$        & 16 & 0  & 0  \\
\bottomrule
\end{tabular*}
\end{table}

\label{sec:storage}
A synapse thus holds 4~bits and receives no per-synapse operand: no numerical multiplicative weight operand, no weight stream
and no weight SNG. Its comparators are attached to activations rather than synapses, since the stream of an activation is shared
by every output channel that reads it. Gate coding removes the multiplication and the weight-side stream, not the parameter: the
code must still be stored and, when it does not fit on chip, fetched. LeNet-5 keeps its codes on chip; VGG16 streams them from DDR (Section~\ref{sec:vgg}).

\subsection{Neuron, Pooling and Output}
\label{sec:neuron}

\begin{figure}[!t]
  \centering
  \includegraphics[width=\columnwidth]{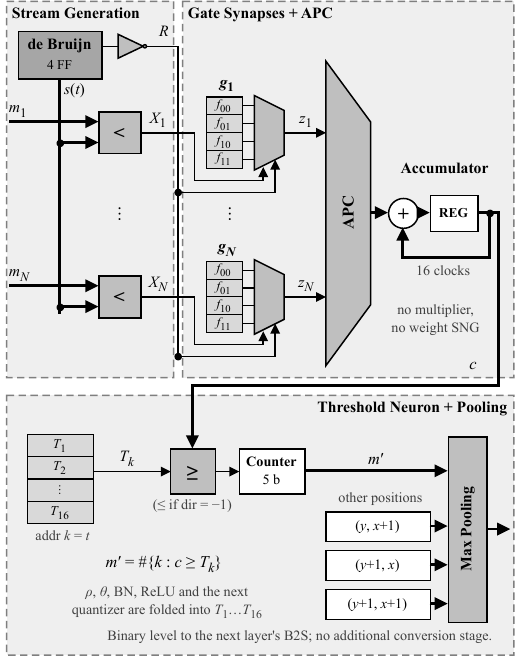}
  \Description{Block diagram of one gate-coded neuron: comparators turn input levels into streams against the shared state, each synapse is a 4-to-1 multiplexer reading its truth table, an accumulator counts over 16 clocks, a serial threshold unit produces the output level, and a 2-by-2 maximum pools levels.}
  \caption{One gate-coded SC neuron: comparators turn the input levels into the streams $X_i$ against the shared $s(t)$, each
  synapse reads the entry $f_{X_iR}$ of its truth table (drawn as a 4:1 multiplexer, in hardware a LUT read), an APC accumulates
  over 16 clocks, one threshold per clock yields the level $\lvl'$, and a $2\times2$ maximum pools levels for the next layer. The APC
  already yields a binary count; no separate conversion stage is needed.}
  \label{fig:neuron}
\end{figure}

\figurename~\ref{fig:neuron} shows our neuron: comparators, gate-coded synapses, an APC and a threshold unit, plus a $2\times2$
maximum for pooling. Unlike a typical SC neuron (e.g.~\cite{frasser2023fully,lu2026energy}), which needs one random source for the
activation streams and another for the weight streams, a whole layer needs only one sequence source: the same de Bruijn state
$s(t)$ encodes the activations and directly provides $R(t)$.

The inputs of a neuron are the 5-bit levels $\lvl_i\in\{0,\dots,16\}$ of the previous layer. A 4-bit comparator turns each into
the stream $X_i(t)$, and in every clock each synapse reads one bit $z_i(t)$ from its truth table at $(X_i(t),R(t))$. The APC
counts the ones among these bits (a popcount) and accumulates over the 16 clocks of a tile; because they form one complete period,
the count $C_j=\sum_i c_{ij}$ is an exact integer. Instead of converting the count back into a stream, we complete the activation
in the binary domain: the count is compared with 16 integer thresholds $T_{j1},\dots,T_{j16}$, and the number of thresholds passed
is the output level,
\begin{equation}
  \lvl'_j=\sum_{\nu=1}^{16}\ind{C_j\ge T_{j\nu}}
  \label{eq:threshold}
\end{equation}
where a neuron with a decreasing activation uses $\ind{C_j\le T_{j\nu}}$, selected by a per-neuron direction bit. Bias, batch
normalization, the per-channel scale, the activation function and quantization are all monotone in $C_j$ and are folded in advance
into the thresholds, so no activation circuit is needed. This is the threshold activation of
FINN~\cite{umuroglu2017finn,blott2018finnr}, here with 16 thresholds and a 17-level output. The hardware compares one threshold
per clock and counts the passes in a 5-bit counter, which fits exactly into the 16 clocks of the next tile
(\figurename~\ref{fig:timing}(b)).

Pooling needs no arithmetic either. The four streams of a $2\times2$ window share $s(t)$ and are fully correlated, so their OR is
the stream of the maximum level, $\ind{s<\lvl_1}\vee\dots\vee\ind{s<\lvl_4}=\ind{s<\max_i\lvl_i}$~\cite{alaghi2013exploiting}, and
the hardware simply takes the maximum of the levels. Earlier SC designs~\cite{frasser2023fully,romaszkan2020acoustic} already use OR-based maxima of correlated
streams, and logic gate networks pool with OR as well~\cite{petersen2024convolutional}.

The output layer has no thresholds and returns $\argmax_j C_j$, with ties resolved to the smallest index. Input pixels are
quantized to the 17 levels, and padding uses level~0. Between layers only 5-bit levels move; streams are regenerated by the
comparators of the consuming layer, and the APC already yields an exact binary count, so no separate conversion stage is needed.

\section{Gradient-Free Post-Training Conversion}
\label{sec:models}

\begin{figure}[!t]
  \centering
  \includegraphics[width=\columnwidth]{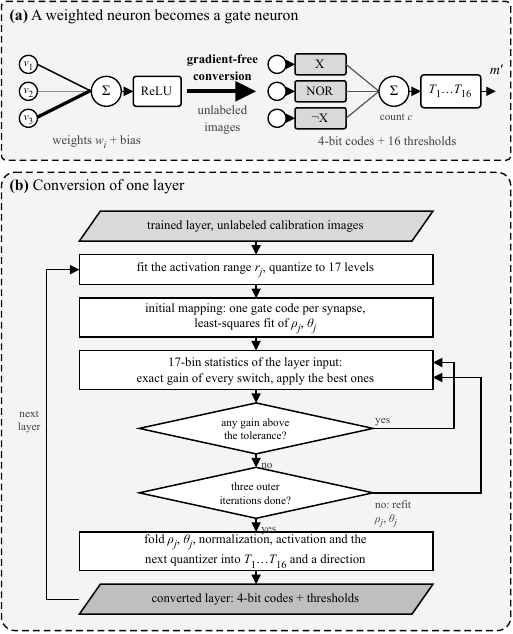}
  \Description{Two-part diagram of the gradient-free conversion: a weighted neuron becomes a gate neuron whose scale, offset, normalization and activation merge into 16 thresholds; and a flow chart of the per-layer procedure with initial mapping, gain computation from 17-bin statistics, greedy code switches and three refits of the channel scale and offset.}
  \caption{Gradient-free post-training conversion. (a)~A weighted neuron becomes a gate neuron: each synapse is replaced by a
  4-bit gate code (illustrative), and the channel scale and offset, the normalization and the activation merge into 16
  thresholds. (b)~The procedure for one layer: the exact gain of every switch follows from 17-bin statistics of the layer input,
  the inner loop continues while a gain remains, and the outer loop refits $\rho_j,\theta_j$ three times.}
  \label{fig:conversion}
\end{figure}

The parameters of a gate network are one 4-bit gate code per synapse and 16 thresholds and a direction bit per neuron. This
section converts a trained FP32 teacher network into a gate network layer by layer, using only a small set of unlabeled
calibration images, without retraining and without gradients (\figurename~\ref{fig:conversion}); the result is a parameter file
for the fixed engine, not a netlist.

\begin{algorithm}[t]
\caption{Layer-output reconstruction of one layer}
\label{alg:recon}
\small
\begin{algorithmic}[1]
\REQUIRE teacher outputs $Y$; input levels $\lvl_{ni}$ produced by the converted layers; initial codes $\gcode_{ji}$
\STATE $U_{nj}\gets\sum_i\varphi_{\gcode_{ji}}(\lvl_{ni})$; fit $\rho_j,\theta_j$ by least squares
\FOR{3 outer iterations}
  \REPEAT
    \STATE $r_{nj}\gets Y_{nj}-\rho_jU_{nj}-\theta_j$; accumulate $H_i(\ell)$ and $E_{ji}(\ell)$
    \STATE compute the gains $G_{ji}(\gcode')$ by~\eqref{eq:gain} for all $j,i,\gcode'$
    \STATE each channel applies the best switch of its $K$ highest-gain synapses; if its error rose, only its largest-gain switch
    \STATE update $U$
  \UNTIL{no gain above tolerance, or the sweep limit}
  \STATE refit $\rho_j,\theta_j$ in closed form
\ENDFOR
\STATE fold $\rho_j$, $\theta_j$, the teacher's normalization and $Q_{17}$ into the thresholds $T_{j1..16}$ and the direction bit
\end{algorithmic}
\end{algorithm}

A gate gives only a two-piece response with slopes in $\{-1,0,1\}$ (Proposition~\ref{prop:count}), so each output channel
shares one scale $\rho_j$ and one offset $\theta_j$, and the gate network approximates the teacher's pre-normalization output $y_j$
as
\begin{equation}
  y_j\approx\rho_j\,u_j+\theta_j,\qquad u_j=\sum_i\varphi_{\gcode_{ji}}(\lvl_i),
  \label{eq:affine}
\end{equation}
where $\varphi_\gcode(\lvl)=c_\gcode(\lvl)/8-1$ is the count of code $\gcode$ rescaled to $[-1,1]$. The gate code represents
the sign and the shape of a weight, and $\rho_j$ carries its magnitude; both $\rho_j$ and $\theta_j$ are finally folded into the
thresholds $T_{j\nu}$ of~\eqref{eq:threshold} and occupy no hardware.

The conversion of a layer has three steps. The first quantizes every teacher channel to 17 levels over a range chosen on the
calibration images. The second picks, for each synapse, the gate code whose response is closest
to $w\cdot x$ (measured under the distribution of its input levels on the calibration images), and alternates three times with a
least-squares fit of $\rho_j,\theta_j$. The third is layer-output reconstruction, the key to recovering accuracy
(Section~\ref{sec:accuracy}): it fits the output of the whole layer to the teacher directly, minimizing
$\|Y_j-\rho_jU_j-\theta_j\|^2$ for every channel, where $U_j$ is computed from the levels produced by the already converted
layers, so that the errors of the preceding layers are compensated in this layer, in line with layer-wise reconstruction in
post-training quantization~\cite{nagel2020up,li2021brecq,frantar2022optimal}. By
Proposition~\ref{prop:count}, this is ternary quantization on the two-segment split $(a,b)$ with a per-channel scale.

The reconstruction is a greedy search: a synapse is switched to another gate code whenever this reduces the error. A VGG16 layer
can have more than two million synapses, each with 15 alternative codes, but every input takes only 17 levels, so the error
reduction of one switch depends only on two small 17-entry tables, the number $H_i(\ell)$ of samples at which input $i$ has
level $\ell$ and the sum $E_{ji}(\ell)$ of channel $j$'s residual over those samples:
\begin{equation}
  G_{ji}(\gcode')=\sum_{\ell=0}^{16}\Bigl(2\rho_j\,\delta(\ell)\,E_{ji}(\ell)-\rho_j^2\,\delta(\ell)^2H_i(\ell)\Bigr),
  \label{eq:gain}
\end{equation}
where $\delta=\varphi_{\gcode'}-\varphi_{\gcode}$. One pass over the calibration data thus gives the exact gains of all codes
for all synapses of a layer (Algorithm~\ref{alg:recon}). In each sweep, every channel applies the best switch of its
$K=\lceil0.1N\rceil$ highest-gain synapses ($N$ is the fan-in); if its error rises instead, it reverts and applies only the
switch with the largest gain. When the sweeps stop, $\rho_j,\theta_j$ are refitted, and this is repeated three times.

The last step is threshold folding: the chain from $C_j$ through~\eqref{eq:affine}, batch normalization, the activation and the
17-level quantization is monotone in $C_j$, so evaluating it for every possible count gives the 16 step points, which are the
thresholds of~\eqref{eq:threshold}, and the direction bit. The folding is exact.

\label{sec:calib}%
Calibration uses \num{1024} (LeNet-5) and \num{4096} (VGG16) unlabeled training images~\cite{nagel2020up}. The VGG16 teacher is a
public CIFAR-10 model~\cite{chenyaofo2021pytorch}, evaluated with black padding to match level~0 (93.73\,\% instead of 93.63\,\%).
Converting VGG16 took 21.5\,min on the GPU of an Apple M4; LeNet-5 took 17.3\,s on the CPU.

\section{Accelerator Architecture}
\label{sec:arch}

\begin{figure}[!t]
  \centering
  \includegraphics[width=0.95\columnwidth]{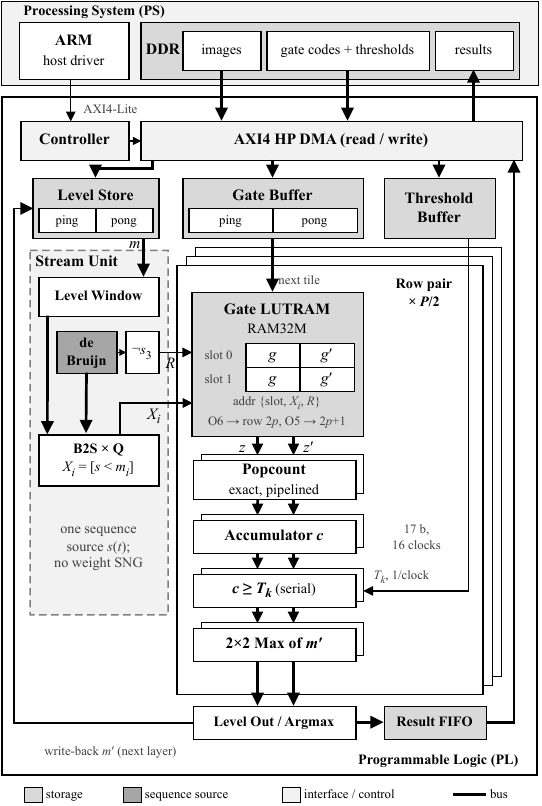}
  \Description{Architecture block diagram: the processing system with DDR holding images, gate packets and results, connected over AXI to a controller, level store, gate buffer, threshold buffer, stream unit, an array of row pairs reading truth tables from LUTRAM, accumulators, serial threshold units, max pooling and a result FIFO.}
  \caption{Architecture common to both accelerators. The PS holds images, gate packets and results in DDR, read and written over
  AXI4 HP DMA; a stream unit derives $X_i$ and $R$ from one de Bruijn source; $P/2$ row pairs read their truth tables from LUTRAM
  (two slots, O6 and O5 serving rows $2p$ and $2p+1$), accumulate over 16 clocks, threshold serially and max-pool on levels.
  Output levels return to the level store, the readout's argmax leaves through the result FIFO. Double boxes: the two rows of a
  pair; thick lines: buses; dashed: control.}
  \label{fig:arch}
\end{figure}

Both accelerators target the Zynq XC7Z020 on an Avnet MicroZed board, run at 142.9\,MHz, and are instances of one architecture
built from the same primitives (\figurename~\ref{fig:arch}). The LeNet-5 accelerator keeps the entire network on chip and pipelines
three fixed engines; the VGG16 accelerator runs every layer on one descriptor-driven engine and streams gate codes from DDR.

\subsection{Common Architecture}
\label{sec:common}

The ARM cores of the processing system (PS) run the driver and hold the images, the gate-code packets (with the thresholds) and the
results in DDR. In the programmable logic (PL), a controller holds the registers, the layer descriptors and the tile sequencer behind
an AXI4-Lite port, and AXI4 masters on the high-performance (HP) ports read images and packets and write results back. A level store,
a gate buffer and a threshold buffer hold the data on chip, the first two as ping-pong halves; storing 5-bit levels instead of
16-bit streams saves 3.2$\times$ in bits.

In the stream unit, a level window holds the levels $\lvl_1,\dots,\lvl_Q$ of the current tile (and those of the next in a shadow
copy), one de Bruijn generator produces $s(t)$ and $R$, and B2S comparators produce $X_i=\ind{s(t)<\lvl_i}$ for every row; to limit
fan-out, $s(t)$, $R$ and the comparators are replicated once per row pair and 64 lanes, with identical sequences.

The array has $P$ rows (output channels or output positions) by $Q$ lanes, organized as $P/2$ row pairs. The truth tables of a row
pair are held in LUTs used as RAM (Section~\ref{sec:lutram}); the $z$ bits of a row are reduced by a pipelined popcount (6-bit
counters, then 4-input adders, then an adder chain) and accumulated over the 16 clocks of a tile, which spans one period. A serial
threshold unit then implements~\eqref{eq:threshold} with one comparison per clock and a 5-bit counter, and a $2\times2$ maximum
pools the levels (a running maximum when the four positions of a window are computed in consecutive tiles). The output levels are
written back to the level store for the next layer; the readout layer skips the thresholds, and its argmax and 10 counts leave
through a result FIFO.

Data movement overlaps the 16-clock tiles
(\figurename~\ref{fig:timing}(b),(c)): while a tile runs, the next tile's codes are written into the idle slot of the gate LUTs and
its levels into the shadow window, the serial thresholds of the previous position run, and at the block level the next packet
streams from DDR into the idle half of the gate buffer. This hides transfers when bandwidth and buffering suffice;
block drains and packet waits (9.3\,\% of VGG16 cycles, Section~\ref{sec:throughput}) remain.

\subsection{Gate Storage in LUTRAM}
\label{sec:lutram}

The truth tables are stored in SLICEM LUTs configured as distributed RAM (RAM32M primitives), so that the gate is a RAM read: the
gate select is the LUT's own read multiplexer, and no decoding logic is needed. The organization of the storage exploits two points.
First, rows $2p$ and $2p+1$ see the same $X_i$ and $R$ at lane $i$, because they read the same activation and the same state; one
$32\times2$ LUT port can therefore hold both rows' truth tables at the address $\{\mathit{slot},X_i,R\}$, and its two outputs O6 and
O5 are the two synapse outputs. This exploits both outputs of one LUT, as LUT mapping and packing techniques do~\cite{lu2025efficient,lu2025novel}. A RAM32M has three such ports with independent read addresses, so one primitive serves six synapses.
Second, engines whose codes change every tile use two slots: one is read by the running tile while the other is written with the
codes of the next tile, and the two are swapped at the end of the tile. The codes are packed as truth-table bit planes, 16 words per
tile, so that every word writes one table entry of many LUTs. Engines with fixed codes (LeNet-5 C1 and C3) use one slot, written at
model load. A one-slot LUT uses only 8 of its 64 bits and a two-slot LUT 16; the LeNet-5 accelerator keeps all of its on-chip codes
in \num{10978} LUTRAM LUTs, and the VGG16 engine holds its double-buffered codes in \num{6065} (Section~\ref{sec:impl}).

\subsection{Two Instances: On-Chip or Streamed Codes}
\label{sec:lenet}

The LeNet-5 accelerator keeps all \num{61470} gate codes and thresholds on chip; the model is written once through AXI4-Lite, and a
DMA reads images from DDR through the HP0 port (896~bytes per image) and writes the results back. It is a pipeline of three engines that hand images on through ping-pong buffers. The C1 engine ($144\times25$ array, 150 codes)
computes $4\times6$ output positions for all 6 channels per tile; the C3 engine ($48\times150$, \num{2400} codes) computes 3 adjacent
positions of one row for all 16 channels and keeps running maxima per row pair for the pooling; their codes are fixed and sit in
one-slot LUTRAM. C5, F6 and OUT run in sequence on the FC array ($24\times128$, \num{58920} codes), whose codes are held in block RAM
and written one tile ahead into the idle LUTRAM slot, with the argmax replacing the thresholds in OUT. The three engines take about
614, 657 and 590 cycles per image, so C3 sets the pipeline interval of 657 cycles.

\label{sec:vgg}\label{sec:weightfree}%
The VGG16 codes (about 7.4\,MB) do not fit on chip, so every layer runs on one engine of $P=32$ rows (output channels) by $Q=256$
lanes (\num{8192} gate lanes) that streams its codes from DDR. Its loops run, outermost first, over output blocks $ob$ of 32
channels, the images of the batch, the output positions and input blocks $ib$ of 256 patch inputs, so the codes of one output block
(at most 590\,kbit) are reused by every position of every image, and each code is read from DDR once per batch of $B=2$ images.

The host lays out one gate packet per (layer, $ob$) contiguously in DDR, holding the codes as truth-table bit planes followed by the
thresholds; two fetchers read the packets in order through the HP0 and HP2 ports and fill the idle half of a ping-pong gate buffer
while the engine uses the other half, without stopping at layer boundaries. All activations stay on chip in an activation store of
\num{24576} words of 80~bits (60 BRAM36), where one word holds the 5-bit levels of 16 channels at one position; the activations are
ordered $(k_y,k_x,\text{channel})$, so one 256-lane input block is exactly 16 consecutive words. Each layer is described by a
descriptor of eight 32-bit words, which can express $3\times3$ convolutions, $1\times1$ layers, $2\times2$ max pooling and
power-of-two feature maps, for up to 16 layers; the fully connected layers fc1 and fc2 run as $1\times1$ layers, so no separate FC
datapath is needed. Per position, the 32 counts feed 32 serial threshold units; pooling layers visit positions in $2\times2$ order
and keep a running maximum, and the readout layer returns the argmax and the 10 counts through a result FIFO.

\section{Experimental Results}
\label{sec:results}

\subsection{Experimental Setup}
\label{sec:setup}

Both accelerators run on an Avnet MicroZed board with a Zynq XC7Z020 (\num{53200} LUTs, \num{106400} flip-flops, 140 BRAM36, 220
DSP slices) under a Linux driver on the ARM cores at 142.9\,MHz. Bitstreams were built with Vivado 2026.1; RTL was simulated with Verilator and Icarus Verilog. LeNet-5 and VGG16 are
evaluated on all 10,000 test images of MNIST and CIFAR-10, respectively~\cite{lecun1998gradient,krizhevsky2009learning}. The
\emph{exact} accuracies in this paper are computed on the full test set with the closed-form integer model, which is identical to
the hardware; the \emph{board} results are measured on the FPGA. Every accuracy comes from a single run; the binomial standard
error on 10,000 images is about 0.11 points for LeNet-5 and 0.28 points for VGG16. $\Lbs=16$, all 16 codes and $R=\neg s_3$ are
fixed in advance with the architecture; the conversion sees only unlabeled training images (Section~\ref{sec:calib}), and the test
sets serve only to report accuracy. Power is measured for the whole board (including the PS and the DDR) while the accelerator
runs, from a shunt resistor in series with the 5-V input, multiplied by the board voltage.

The VGG16 model on the board comes from the conversion of Section~\ref{sec:models}. On the board we ran two LeNet-5 models, the converted one
and one trained directly as a gate network with the relaxation of~\cite{petersen2022deep}: a distribution over the 16 codes is annealed into a hard choice, with hard
gates and a straight-through gradient~\cite{bengio2013estimating} in the last three of 15 epochs (last epoch kept). Both routes
share the export, packing and golden-generation path.

\subsection{Accuracy and Quantization Baselines}
\label{sec:accuracy}

Table~\ref{tab:accuracy} summarizes accuracy. On LeNet-5, the gate network on the board reaches 98.96\,\%, 0.17 points below the
FP32 LeNet-5; the gradient-free conversion reaches 98.75\,\% on the board, of whose 0.38-point loss 0.13 points are due to the 17-level
activations alone. The converted VGG16 reaches 91.35\,\%, 2.38 points below its FP32 ReLU teacher (93.73\,\%).
Rounding the teacher's input and activations to 17 levels without any other change costs 1.46 points (92.27\,\%); this is not a
bound for the gate network, because for numeric weights refitting a per-channel affine after each layer recovers the loss (see
below).

\begin{table}[t]
\centering
\caption{Accuracy (\%). Exact: closed-form integer model on the full test set, identical to the hardware. Board: all \num{10000}
test images, every run with zero mismatches against the golden model.}
\label{tab:accuracy}
\footnotesize
\setlength{\tabcolsep}{3pt}
\begin{tabular*}{\columnwidth}{@{\extracolsep{\fill}}l l r r@{}}
\toprule
Network & Obtained by & Exact & Board \\
\midrule
\multicolumn{4}{@{}l}{\emph{LeNet-5, MNIST}} \\
FP32 teacher                   & training                          & 99.13 & -- \\
\quad 17-level activations     & quantization only                 & 99.00 & -- \\
Gate LeNet-5                   & direct gate training              & 98.96 & 98.96 \\
Gate LeNet-5                   & conversion (gradient-free)        & 98.75 & 98.75 \\
\midrule
\multicolumn{4}{@{}l}{\emph{VGG16, CIFAR-10}} \\
FP32 teacher, black padding    & training~\cite{chenyaofo2021pytorch} & 93.73 & -- \\
\quad 17-level input, act.     & quantization only                 & 92.27 & -- \\
Gate VGG16                     & conversion, initial mapping       & 86.54 & -- \\
Gate VGG16                     & conversion, reconstruction        & 91.35 & 91.35 \\
\bottomrule
\end{tabular*}
\end{table}

Layer-output reconstruction is what recovers the accuracy. When the VGG16 layers are converted one after another with the
activation-aware mapping and channel scale alone, accuracy drops to 79.58\,\% after the first layer and settles around 86.5\,\%. With
reconstruction, converting the first layer, which also quantizes the input to 17 levels (1.05 points on its own), costs 4.9 points
(88.84\,\%); converting the second layer, fitted on the first layer's converted outputs, recovers 2.7 of them (91.53\,\%), and
accuracy then stays between 90.65\,\% and 92.05\,\% through the remaining layers.

\label{sec:bitexact}%
The board accuracy equals the exact accuracy because of two levels of bit-exact verification: in Verilator, the RTL was compared
against the closed-form golden model at every layer boundary (LeNet-5 on all 10,000 test images with DDR latency and random stalls,
the VGG16 engine on 20 images), and on the board the driver compared every prediction and output-count vector of both accelerators
on all 10,000 test images without a single mismatch.

\label{sec:ptq}%
To place the conversion among standard methods, we quantized the weights of the same VGG16 teacher with the same budget: the same
17-level input and activations with ranges recalibrated after every layer, the same \num{4096} unlabeled calibration images, the
layers in the same order, and one scale per output channel. Table~\ref{tab:ptq} reports rounding to the nearest grid point (RTN),
RTN followed by the per-channel affine refit that the conversion uses, and GPTQ~\cite{frantar2023gptq} followed by the refit.
Numeric weights are the more accurate representation: at the same per-synapse parameter width, 4-bit integers reach 92.97\,\%
against 91.35\,\% for the 4-bit codes, and even 3-bit integers reach 92.52\,\%, since seven equally spaced values on one slope fit the
smooth weights of a trained network better than a choice of three slopes per half range. Within the gate representation, the conversion is what recovers the accuracy: layer-output
reconstruction adds 4.81 points to the initial mapping, whereas GPTQ applied to the same function class---ternary weights on the
split $(a,b)$, mapped to the nine code pairs and evaluated with the exact integer model---reaches only 90.11\,\%. The gate
representation therefore does not buy accuracy; it buys a runtime-programmable, multiplier-free datapath (Section~\ref{sec:impl}),
and the conversion makes it usable on a deep network.

\begin{table}[t]
\centering
\caption{Post-training quantization of the same VGG16 teacher (accuracy, \%, 10,000 CIFAR-10 test images; 17-level activations,
\num{4096} calibration images, one scale per output channel).}
\label{tab:ptq}
\footnotesize
\setlength{\tabcolsep}{3pt}
\begin{tabular*}{\columnwidth}{@{\extracolsep{\fill}}l r r r r@{}}
\toprule
Weights & Bits & RTN & RTN + refit & GPTQ + refit \\
\midrule
INT8                               & 8    & 92.37 & 93.22 & 93.33 \\
INT4                               & 4    & 89.66 & 92.99 & 92.97 \\
INT3                               & 3    & 66.71 & 91.80 & 92.52 \\
Ternary on $\lvl$                  & 1.58 & 10.00 & 85.95 & 88.57 \\
Binary                             & 1    & 10.00 & 27.46 & 55.64 \\
Gate class, ternary on $(a,b)$     & 4    & --    & --    & 90.11 \\
\midrule
Gate codes, Algorithm~\ref{alg:recon} & 4 & \multicolumn{3}{r}{91.35} \\
\bottomrule
\end{tabular*}\\[2pt]
\parbox{\columnwidth}{\scriptsize Refit: per-channel $y=sz+t$ fitted to the teacher's pre-normalization output, as in the
conversion. FP32 teacher with 17-level input and activations and no refit: 92.27\,\%.}
\end{table}

\begin{table}[t]
\centering
\caption{Post-implementation results on the XC7Z020 at 142.9\,MHz (Vivado 2026.1).}
\label{tab:impl}
\footnotesize
\setlength{\tabcolsep}{2pt}
\begin{tabular*}{\columnwidth}{@{\extracolsep{\fill}}l r r r r r r@{}}
\toprule
Design & LUT & LUTRAM & FF & BRAM & WNS\,(ns) & Power\,(W) \\
\midrule
LeNet-5   & \num{42784} (80.4) & \num{10978} (63.1) & \num{48976} (46.0) & 24 (17.1) & $+0.086$ & 3.33 \\
VGG16     & \num{27859} (52.4) & \num{6065} (34.9)  & \num{29929} (28.1) & 124 (88.6) & $+0.051$ & 3.81 \\
\bottomrule
\end{tabular*}\\[2pt]
\parbox{\columnwidth}{\scriptsize Neither design uses a DSP slice; both use the default implementation strategy. BRAM: block-RAM
tiles in RAMB36 equivalents. In parentheses: \% of the device. Power: measured, whole board.}
\end{table}

\begin{table*}[t]
\centering
\caption{Related FPGA accelerators on MNIST (top) and CIFAR-10 (bottom). Acc.: B board, M model. Power: b board, measured; c chip,
estimated; u not stated. (d): derived. $^\ast$ImageNet (top-5 for Alawad).}
\label{tab:peers}
\footnotesize\renewcommand{\arraystretch}{0.92}
\setlength{\tabcolsep}{3.4pt}
\begin{tabular*}{\textwidth}{@{\extracolsep{\fill}}l l l l r c r r r r r@{}}
\toprule
Design & Device & Arithmetic & Network & Acc.\,(\%) & & MHz & img/s & LUT & DSP & Power\,(W) \\
\midrule
\multicolumn{11}{@{}l}{\textbf{MNIST (LeNet-class networks)}} \\
\multicolumn{11}{@{}l}{\quad\emph{Stochastic computing}} \\
Ours, LeNet-5 & XC7Z020 & gate SC & LeNet-5 & 98.96 & B & 142.9 & \num{217375} & \num{42784} & 0 & 3.33\,b \\
Muthappa~\cite{muthappa2020hardware} & XC7Z020 & SC, 9 bit & LeNet-5-like & 98.13 & B & 60 & 170 & \num{27779} & 0 & 3.72\,b \\
Frasser~\cite{frasser2023fully} & Arria 10 & SC, 8 bit & LeNet-5 & 97.6 & M & 150 & \num{294118} & 343k\,ALM & 0 & 21\,c \\
Frasser~\cite{frasser2024optimizing} & Arria 10 & SC, 6 bit & LeNet-5 & 97.64 & B & 150 & \num{1190476} & 318k\,ALM & 0 & 4.9\,u \\
Lee~\cite{lee2024stochastic} & Kintex-7 & SC, 8 bit & 3-layer CNN & 98.22 & M & 110 & \num{429688} & \num{153151} & 0 & 6.757\,c \\
Rossell\'o~\cite{rossello2023highly} & Arria 10 & SC, 8 bit & morph.\ MLP & 97.25 & B & 150 & 590k & 170.5k\,ALM & 0 & 2.59\,u \\
\multicolumn{11}{@{}l}{\quad\emph{Binarized networks}} \\
FINN~\cite{umuroglu2017finn} & Z7045 & W1A1 & MLP & 98.4 & B & 200 & 1,561k & \num{82988} & -- & 22.6\,b \\
Vo~\cite{vo2022deep} & ZU3EG & W1A1 & BNN CNN & 98.4 & M & 300 & 1,531k & \num{26780} & 0 & 1.795\,c \\
\multicolumn{11}{@{}l}{\quad\emph{Floating point}} \\
Dai~\cite{dai2019accelerator} & XC7Z020 & FP32 & LeNet-5 & -- & & 100 & 109\,(d) & \num{14659} & 125 & 1.8\,u \\
Cho~\cite{cho2021fpga} & ZU9EG & FP32 & LeNet-5 & 98.63 & M & 106 & 98.6\,(d) & \num{52406} & 199 & -- \\
Khan~\cite{khan2025design} & XC7Z020 & FP32 & LeNet-5 & -- & & 123.5 & 4.6 & \num{10718} & 26 & -- \\
\midrule
\multicolumn{11}{@{}l}{\textbf{CIFAR-10 (except where ImageNet is noted)}} \\
\multicolumn{11}{@{}l}{\quad\emph{Stochastic and unary computing}} \\
Ours, VGG16 & XC7Z020 & gate SC & VGG16 & 91.35 & B & 142.9 & 185.5 & \num{27859} & 0 & 3.81\,b \\
HBUNN~\cite{faraji2019hbunn} & VU440 & binary-unary & ResNet-18 & 87.07 & M & ${\approx}285$ & 278k & \num{1009}k & 0 & -- \\
Alawad~\cite{alawad2018scalable} & Virtex-6 & SC & VGG16$^\ast$ & 86.77$^\ast$ & M & 200 & 18.9 & -- & -- & 3.61\,u \\
\multicolumn{11}{@{}l}{\quad\emph{Binarized networks}} \\
Zhao~\cite{zhao2017accelerating} & XC7Z020 & W1A1 & BinaryNet & 88.54 & M & 143 & 168\,(d) & \num{46900} & 3 & 4.7\,b \\
FINN-R~\cite{blott2018finnr} & XC7Z020 & W1A1 & CNV-6 & 80.10 & M & 100 & 2.9k\,(d) & \num{25770} & -- & 2.25\,b \\
\multicolumn{11}{@{}l}{\quad\emph{Fixed and floating point}} \\
Khaki~\cite{khaki2025optimizing} & ZU3EG & INT8 & VGG16 & 89.54 & B & 325 & \num{1534}\,(d) & \num{38418} & 326 & -- \\
Angel-Eye~\cite{guo2018angeleye} & XC7Z020 & INT8 & VGG16$^\ast$ & -- & & 214 & 2.7\,(d) & \num{29867} & 190 & 3.5\,u \\
DiCecco~\cite{dicecco2016caffeinated} & Virtex-7 & FP32 & VGG-A$^\ast$ & -- & & 200 & 3.67\,(d) & -- & \num{1307} & -- \\
\bottomrule
\end{tabular*}\\[2pt]
\parbox{\textwidth}{\scriptsize ALM: adaptive logic modules of the Intel devices. FINN: board power at the wall (8.8\,W for the chip). Khaki: throughput from the stated 0.652\,ms per frame. HBUNN: Vivado synthesis, clock from the critical-path delay.}
\end{table*}

\subsection{Implementation and Throughput}
\label{sec:impl}

Table~\ref{tab:impl} lists post-implementation resources and timing of the two accelerators; neither uses a DSP slice. The LeNet-5
accelerator (\num{13872} gate lanes) uses 80.4\,\% of the LUTs and 94.7\,\% of the slices; its LUTRAM (\num{10978} LUTs, 63\,\% of
the SLICEM LUTs) holds the C1, C3 and FC codes. The VGG16 accelerator (\num{8192} gate lanes) uses 52\,\% of the LUTs; its 124
BRAM36 (89\,\%) hold the activation store and the gate buffer, so block RAM, not logic, limits its batch size
(Section~\ref{sec:weightfree}).

\label{sec:throughput}%
Throughput is measured on the board; equivalent GOPS count a synapse evaluation as two operations, a normalization only (a
gate is not a MAC), so images/s, accuracy and energy per image are the primary metrics. The LeNet-5 accelerator processed the 10,000 test images, already in DDR, in 46.0\,ms:
\num{217375}~img/s, or 657 cycles (4.60\,\textmu s) per image, the steady-state pipeline interval set by C3, not the latency of one image. For the \num{416520} synapse evaluations of an image this is 181.1 equivalent GOPS, 73\,\% of the array's
peak of 247.7 equivalent GOPS and 4.23 equivalent GOPS per thousand LUTs, with 84.9\,\% of the lane slots doing useful work. The model is written once
in 2.9\,ms; afterwards the accelerator reads no parameters, only 896~bytes per image. The board draws 3.33\,W, or 15.3\,\textmu J per image and 54.4 equivalent GOPS/W.

The converted VGG16 needs \num{770131} cycles per image on the board (\num{775133} in simulation) and classified the 10,000 test
images in 53.91\,s, 185.50~img/s: for the \num{313725952} evaluations per image (fc1 and fc2 counted as $512\times512$ each) this
is 116.4 equivalent GOPS, 80\,\% of the array's peak and 4.18 equivalent GOPS per thousand LUTs; the board draws 3.81\,W, or 20.5\,mJ per image and 30.6 equivalent GOPS/W. Its
gate packets occupy 8.35\,MB per batch of two, so the board read \num{4175888}~bytes per image over HP0 and HP2 at about 774\,MB/s
and waited for packets during 9.3\,\% of its cycles, in the layers with $2\times2$ and $1\times1$ feature maps where a packet
serves few positions.

\subsection{Comparison With Related Accelerators}
\label{sec:peers}

Table~\ref{tab:peers} groups related work on MNIST and on CIFAR-10 by arithmetic. Devices, networks, verification scope and
power boundaries differ, so the table gives context, not a normalized area ranking; we compare within each group.

On MNIST, our LeNet-5 is more accurate on the board (98.96\,\%) than the other SC designs (97.25--98.22\,\%) and about three orders
of magnitude faster than the SC LeNet-5 on the same device~\cite{muthappa2020hardware} at similar board power (3.33 against
3.72\,W). The SC designs of~\cite{frasser2023fully,frasser2024optimizing,lee2024stochastic,rossello2023highly} are larger, fully
unrolled and faster, with resources in Intel ALMs or Xilinx LUTs that do not compare directly, and a network fixed in the circuit; the binarized
designs~\cite{umuroglu2017finn,vo2022deep} also generate hardware per network, and the floating-point
ones~\cite{dai2019accelerator,cho2021fpga,khan2025design} rely on 26--199 DSP slices and reach at most about 110~img/s.

On CIFAR-10, among the works we surveyed no stochastic or unary FPGA accelerator runs a VGG-class network on a board: the closest,
HBUNN~\cite{faraji2019hbunn}, unrolls a binary-unary ResNet-18 (87.07\,\%, synthesis) on about a million LUTs, and the SC VGG16
of~\cite{alawad2018scalable} targets ImageNet with performance from cycle counts. On the same device, our VGG16 is
2.81 points more accurate than the BinaryNet accelerator~\cite{zhao2017accelerating} at similar throughput (185.5 against
168~img/s) and lower board power (3.81 against 4.7\,W); FINN-R's CNV-6~\cite{blott2018finnr} is faster and draws less power but
needs only about 0.12\,GOp per image and is 11.25 points less accurate. The 8-bit~\cite{khaki2025optimizing,guo2018angeleye} and
floating-point~\cite{dicecco2016caffeinated} VGG accelerators use 190--1,307 DSP slices and ours none; ours reports the highest
accuracy among the CIFAR-10 designs in the table.

\subsection{Comparison With INT3 and INT4 Engines}
\label{sec:intcmp}

\begin{table}[t]
\centering
\caption{Gate-coded versus DSP-free INT4 and INT3 VGG16 engines at equal throughput for stream lengths $\Lbs=4$ to 32.}
\label{tab:intcmp}
\footnotesize\renewcommand{\arraystretch}{0.92}
\setlength{\tabcolsep}{3.2pt}
\begin{tabular*}{\columnwidth}{@{\extracolsep{\fill}}r r r r r r r r@{}}
\toprule
 & & \multicolumn{3}{c}{LUT (k)} & \multicolumn{3}{c}{Accuracy (\%)} \\
\cmidrule(lr){3-5}\cmidrule(l){6-8}
$\Lbs$ & img/s & Gate & INT4 & INT3 & Gate & INT4 & INT3 \\
\midrule
4  & 384 & \textbf{17.7} & 36.3 & 26.3 & 89.52 & 91.17 & 90.71 \\
8  & 300 & \textbf{18.2} & 31.7 & 20.6 & 90.93 & 92.70 & 92.28 \\
12 & 231 & 18.7 & 23.4 & 16.0 & 91.38 & 92.85 & 92.40 \\
16 & 185 & 18.0 & 19.7 & 15.1 & 91.76 & 92.98 & 92.62 \\
20 & 154 & 18.5 & 17.0 & 13.4 & 91.61 & 93.14 & 92.81 \\
24 & 131 & 19.9 & 14.9 & 12.0 & 91.59 & 93.20 & 92.81 \\
28 & 115 & 19.7 & 13.8 & 11.3 & 91.69 & 93.48 & 93.02 \\
32 & 102 & 18.2 & 14.0 & 11.5 & 91.64 & 93.35 & 93.13 \\
\bottomrule
\end{tabular*}\\[2pt]
\parbox{\columnwidth}{\scriptsize $\Lbs=16$: post-implementation, bit-exact in simulation; the gate engine runs at 185.5~img/s on
the board. Other $\Lbs$: cycle model and estimated LUTs, INT engines sized for equal throughput. Accuracy: exact integer models,
one gate conversion per $\Lbs$ (board model: 91.35\,\% at $\Lbs=16$).}
\end{table}

To compare gate coding with mainstream low-bit quantization, we built DSP-free INT4 and INT3 engines that replace the synapse
array of the VGG16 engine by LUT multipliers of 4- or 3-bit weights and 17-level activations, with weights quantized by GPTQ;
they keep the controller, buffers and DDR schedule. The board design (Table~\ref{tab:impl}: \num{27859} LUTs,
engine \num{27292} out of context) runs the 91.35\,\% model at 185.5~img/s; the gate engine of Table~\ref{tab:intcmp} is an
optimized one (shared B2S per lane, compressor-tree popcount; \num{18037} LUTs at $\Lbs=16$, post-implementation and
bit-exact), and its $\Lbs=16$ sweep model (91.76\,\%) is not the board model, so its resources should not be combined with
the board's power and accuracy. At $\Lbs=16$, all three engines meet timing at 142.9\,MHz with 124 BRAM36 and no DSP slice.

Table~\ref{tab:intcmp} shows the trade-off. The gate array stays at 17.7--19.9\,k LUTs for every stream length, because a synapse
is a 4-entry truth table whatever $\Lbs$ is, and $\Lbs$ only sets the number of clocks per evaluation; an integer engine instead
needs more multipliers to deliver the same throughput when the evaluation is shorter. At $\Lbs=16$, INT3 is the smallest engine
and the gate engine is 8\,\% smaller than INT4. At short streams, i.e., low precision, the gate engine is the smallest: at
$\Lbs=8$ it needs 12\,\% fewer LUTs than INT3 and 43\,\% fewer than INT4, and at $\Lbs=4$ 33\,\% and 51\,\% fewer, for
1.2--1.8 points of accuracy. The stream length thus gives the gate design an accuracy--throughput trade-off at nearly constant
area. Shorter streams need a wider code-write port and code buffer, which are not yet built, and at $\Lbs=4$ the code buffer of
either engine exceeds the free block RAM of the device.

\section{Conclusion}
\label{sec:conclusion}
\label{sec:limitations}

We presented gate-coded SC neural-network accelerators whose synapses carry no numerical multiplicative weight operand: each synapse
is a runtime-programmable two-input Boolean function in distributed LUTRAM, and over a complete 16-clock period its count is a
closed-form function of the input level, which yields golden models for bit-exact verification and a gradient-free conversion of
trained FP32 networks. On a Zynq XC7Z020, LeNet-5 (98.96\,\% on MNIST, \num{217375}~images/s) and VGG16 (91.35\,\% on CIFAR-10,
185.5~images/s) run bit-exact on the board without a DSP slice; a gate engine needs fewer LUTs than INT4 at stream length 16
and, in models, than INT3 at lengths 8 and 4. Numeric 3- and 4-bit
weights remain more accurate at the same parameter width, and the evaluation covers one device and two datasets. Future work is to
realize per-layer stream lengths in the RTL, which needs a threshold unit that compares several thresholds per clock and a wider
code-write port, and to keep activations in DDR so that the engine can run networks whose feature maps do not fit on chip.

\paragraph{Code availability} The RTL of both accelerators, the gradient-free conversion, the closed-form golden models and
the scripts that reproduce the results in this paper are available at \url{https://github.com/Sheng1994/gate-coded-sc}.

\paragraph{Use of generative AI} Generative AI tools were used to assist with code development. The authors reviewed and
tested the code, and take full responsibility for the design, the experiments and all results reported in this paper.

\clearpage
\bibliographystyle{ACM-Reference-Format}
\balance
\bibliography{refs}

\end{document}